\documentclass[aps,prl,10pt,nofootinbib,twocolumn,floatfix]{revtex4-2}
\usepackage[nodisplayskipstretch]{setspace}
\usepackage{xcolor}
\usepackage{amssymb}
\usepackage{amsmath}
\usepackage{bm}
\usepackage{etoolbox}
\usepackage[colorlinks=true,linkcolor=blue,citecolor=blue,urlcolor=blue]{hyperref}
\usepackage{graphicx}
\usepackage[english]{babel}
\definecolor{desycyan}{rgb}{0.00,0.68,0.93}
\newcommand{\Cfifty}{-2.790\,295\,999\,476\,5(1)}
\newcommand{\Za}{Z\alpha}
\newcommand{\pq}{\phantom{-}}

\makeatletter
\patchcmd{\NAT@citexnum}{--\NAT@penalty}{-\NAT@penalty}{}{}

\newcommand{\PRLappendixtitle}{%
  \par
  \onecolumngrid@push
  \addvspace{0.8cm plus 1ex minus .2ex}%
  \noindent
  \hbox to\textwidth{\hfil\normalfont\large\bfseries Appendix\hfil}%
  \par
  \addvspace{0.5cm}%
  \onecolumngrid@pop
}
\makeatother

\begin{document}

\title{\sffamily\bfseries Complete Three-Loop Binding Correction to the Lamb Shift}

\author{Zhengwen Liu}
\affiliation{School of Physics and Shing-Tung Yau Center, Southeast University, Nanjing 210096, China}

\begin{abstract}
The Lamb shift provides a precision test of bound-state quantum electrodynamics and helps determine the Rydberg constant. We present the first complete calculation of the nonrecoil three-loop binding correction of order $\alpha^3(\Za)^5m$ and find the coefficient $C_{50}=\Cfifty$. At this order, vacuum polarization cancels most of the self-energy contribution. Light-by-light scattering accounts for 65\% of the net correction, up from 2\% at two loops. The $C_{50}$ term lowers the 1S level by 89~Hz in hydrogen and 2.86~kHz in $^4$He$^+$. Replacing the $C_{50}$ estimate used in the CODATA 2022 adjustment removes theoretical uncertainties of 0.34 and 11~kHz, respectively.
\end{abstract}
\maketitle

\noindent{\bf Introduction.}~In 1947, microwave spectroscopy revealed a splitting between the 2S$_{1/2}$ and 2P$_{1/2}$ levels of hydrogen, which are degenerate in the Dirac theory for a point nucleus~\cite{Lamb:1947zz}. The electron self-energy accounts for most of this Lamb shift. Emission and reabsorption of a virtual photon shift the two levels by different amounts~\cite{Bethe:1947id}. Bethe's explanation helped shape renormalized quantum electrodynamics (QED). The self-energy also dominates the leading binding correction to S levels at one and two loops. At three loops, even the sign of this correction was uncertain.

\vskip 4pt
Nearly eight decades later, hydrogen spectroscopy probes QED at three loops. The experimental uncertainty in the 2S-6P frequency has reached the level of the full three-loop contribution~\cite{Maisenbacher:2026nau}. The 2S-2P, 1S-3S and \mbox{2S-$n$S} transitions provide complementary tests~\mbox{\cite{Bezginov:2019mdi,Grinin:2020txk,Bullis:2026ebw}}. The \mbox{1S-2S} frequency, measured to a few parts in $10^{15}$~\cite{Parthey:2011lfa,Matveev:2013orb}, determines the Rydberg constant~\cite{Mohr:2024kco} when combined with QED predictions and the proton charge radius from muonic hydrogen~\cite{Pohl:2010zza,Antognini:2013txn}. In a recent determination, the 1S QED correction and the proton radius contributed comparably to the uncertainty~\cite{Maisenbacher:2026nau}. The \mbox{1S-2S} transition in He$^+$ offers a test in a more strongly bound system. Laser excitation has been demonstrated in $^3$He$^+$~\cite{Grundeman:2023juv}, and a feasibility study projects a frequency uncertainty of 10~kHz for a trapped helium ion~\cite{deVelasco:2026qcr}.

\vskip 4pt
For a nucleus of charge $Ze$, the nonrecoil radiative shift of an $n$S level admits a double expansion in the fine-structure constant $\alpha$ and the binding parameter $\Za$~\cite{Eides:2000xc}. Each radiative loop contributes a factor of $\alpha$. At two and three loops, the leading term in $\Za$ follows from the low-momentum behavior of the free-electron form factors and vacuum polarization. The leading binding correction, of relative order $\Za$, arises from the exchange of two Coulomb photons with momenta of order the electron mass $m$. The one-loop result dates to the early 1950s~\mbox{\cite{Karplus:1951zz,Baranger:1951zz,Karplus:1952zza,Baranger:1953zz}}. The two-loop calculation in the 1990s~\cite{Pachucki:1994ega,Eides:1995ey} resolved a discrepancy between the predicted and measured 1S Lamb shifts~\cite{Weitz:1994zz}.

\vskip 4pt
At three loops, the leading coefficient $C_{40}$ is known analytically~\cite{Melnikov:1999xp}. The calculation of $C_{50}$, the coefficient at order $\alpha^3(\Za)^5m$, remained incomplete for two decades. Eides and Shelyuto calculated all vacuum-polarization contributions with at most one radiative photon on the atomic electron line~\cite{Eides:2003ft,Eides:2006hg}. For the pure self-energy and for vacuum-polarization insertions in the two-loop self-energy, only certain one-particle-reducible diagrams had been evaluated~\cite{Eides:2004yw,Eides:2006hg}. The light-by-light contribution was entirely missing.

\vskip 4pt
Using the low- and high-momentum limits of the scattering amplitude to estimate the missing terms, Karshenboim and Shelyuto obtained $C_{50}={\color{red}-3.3\pm10.5}$~\cite{Karshenboim:2019siz}. This estimate, adopted in the CODATA 2022 adjustment~\cite{Mohr:2024kco}, was one of the three largest sources of QED uncertainty in the hydrogen 1S energy~\cite{Karshenboim:2019iuq}. Even after recent two-loop calculations beyond order $\alpha^2(\Za)^5m$~\cite{Yerokhin:2024cyw,Czarnecki:2026b60}, $C_{50}$ remained a major source of uncertainty in the predicted 2S-6P frequency.

\vskip 4pt
We present the first complete calculation of $C_{50}$ in the nonrecoil limit, with two main results. \emph{First,} we find $C_{50}={\color{desycyan}\Cfifty}$, with a relative uncertainty of $4\times10^{-14}$. This result is fourteen orders of magnitude more precise than the earlier estimate and removes uncertainties of 0.34~kHz and 11~kHz from the 1S energies of hydrogen and $^4$He$^+$, respectively. \emph{Second,} vacuum polarization cancels most of the self-energy contribution to $C_{50}$. Light-by-light scattering, in which photons interact through a virtual electron loop, thus accounts for 65\% of $C_{50}$, up from 2\% of the two-loop coefficient $B_{50}$.

\vskip 4pt
\noindent{\bf Hard two-photon exchange.}~In units with $\hbar=c=1$, the nonrecoil radiative shift of an $n$S level at $L$ loops takes the form
\begingroup
\medmuskip=2mu \thickmuskip=3mu \renewcommand{\mintagsep}{.3em}
\begin{align}
\Delta E^{(L)}_{n{\rm S}} &= \frac{\alpha^L}{\pi^L}\frac{(\Za)^4m_r^3}{n^3m^2}\bigl(X_{41}\mathcal L+X_{40}+\Za\,X_{50}+\cdots\bigr)\,.
\label{eq:expansion}
\end{align}
\endgroup
Here $X=A,B,C$ for $L=1,2,3$, respectively. We retain the reduced mass $m_r$ in the prefactor and in $\mathcal L=\ln[(m/m_r)(\Za)^{-2}]$. The logarithm at order $(\Za)^4$ occurs only at one loop, so $B_{41}=C_{41}=0$.

\vskip 4pt
To determine $X_{50}$, we treat the nucleus as a static point charge and consider the exchange of two Coulomb photons. The characteristic Coulomb momenta are of order $m$, far above the atomic scale $\Za\,m_r$. We can therefore evaluate the forward scattering amplitude for a free electron at rest. Replacing the bound-state wave function by its value at the origin gives the shift at order $(\Za)^5$~\cite{Pachucki:1994ega,Eides:1995ey,Dowling:2009md},
\begin{align}
\Delta E_{n{\rm S}} &= |\psi_n(0)|^2\int\!\frac{d^3k}{(2\pi)^3}\,\Big(\frac{4\pi\Za}{\bm k^2}\Big)^{\!2}\,T(K)\,.
\label{eq:dE}
\end{align}
All dependence on $n$ and $m_r$ at this order enters through the density $|\psi_n(0)|^2=(\Za\,m_r)^3/(\pi n^3)$. Thus $X_{50}$ is common to all $n$S states. The density at the origin vanishes for nonzero orbital angular momentum.

\vskip 4pt
The Coulomb photons carry four-momenta $\pm k$, with $k=(0,\bm k)$ and $K=|\bm k|$. We define $T(K)$ as half the $00$ component of the spin-averaged forward virtual Compton amplitude with the two external electromagnetic couplings removed. The factor $1/2$ avoids double counting of photon orderings in the integral over $\bm k$. We include vacuum polarization on the Coulomb lines in $T(K)$. The expansion $T=\sum_L(\alpha/\pi)^LT^{(L)}$ starts with the Born term $T^{(0)}=-2m/K^2$, which fixes the sign and normalization. Angular integration in~\eqref{eq:dE} gives
\begin{align}
X_{50} &= \frac{8m^2}{\pi}\int_0^\infty\!\frac{dK}{K^2}\,T^{(L)}(K)\,.
\label{eq:X50}
\end{align}
Equations~\eqref{eq:dE} and~\eqref{eq:X50} use four-dimensional notation. We regulate the singular integrals in $d=4-2\epsilon$ dimensions. The infrared-divergent terms in the small-$K$ expansion correspond to lower orders in $\Za$. Their integrals over the full range of $K$ are scaleless and vanish in dimensional regularization.

\begin{figure}[t]
\centering
\raisebox{-\dp\strutbox}{\includegraphics{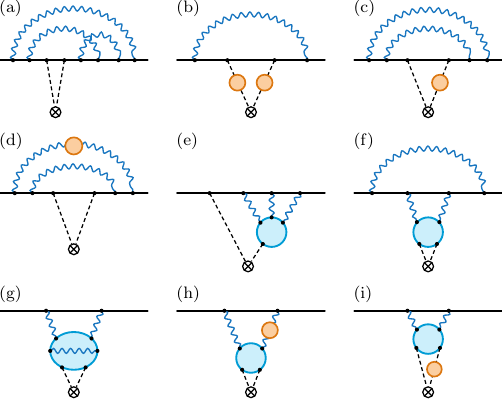}}
\caption{Representative diagrams for the nine gauge-invariant contributions to $C_{50}$ in Table~\ref{tab:results}. Two Coulomb photons (dashed lines) couple the nucleus ($\otimes$) to the atomic electron, a closed electron loop, or both. Solid and wavy lines denote electrons and radiative photons, respectively. Orange disks represent vacuum-polarization insertions, and light-blue disks represent closed electron loops with four external photons.}
\label{fig:sets}
\end{figure}

\vskip 4pt
Figure~\ref{fig:sets} shows three classes of diagrams. In the pure self-energy set (a), all three radiative photons begin and end on the atomic electron line. Set (b) contains vacuum-polarization diagrams with at most one radiative photon on this line. In the two-loop self-energy diagrams, the vacuum-polarization insertion is on a Coulomb line in (c) and on a radiative photon line in (d). In the light-by-light sets (e)-(i), four photons connect a closed loop to the rest of the diagram. Both Coulomb photons couple to the loop in (f)-(i), whereas only one does so in (e).

\vskip 4pt
These classes exhaust the nonrecoil contributions of order $\alpha^3(\Za)^5m$ from electrons and photons. Furry's theorem excludes closed electron loops with an odd number of photon vertices. Two light-by-light subgraphs or four radiative photons connecting a closed loop to the rest of the diagram require at least four loops. Each additional hard Coulomb photon introduces another power of $\Za$. We omit loops of heavier particles, which are suppressed by inverse powers of their masses.

\vskip 4pt
\noindent{\bf The forward amplitude at all momenta.}~The low-momentum expansion determines $C_{40}$, but $C_{50}$ requires $T^{(3)}$ over the full range of $K$. By integrating over $K$ last, we reduce a four-loop on-shell problem to a three-loop amplitude with one kinematic variable, $x=K^2/m^2$.

\vskip 4pt
We generate the diagrams with our own code and evaluate Dirac traces with FORM~\cite{C50:FORM5}. The 296 diagrams in (a) fall into 25 integral families. Sets (a) and (d)-(h) involve 44 three-loop families in total, with up to 870 master integrals per family. Sets (c) and (i) factorize into a two-loop amplitude and the one-loop vacuum polarization. We treat the eight subsets of (b) separately (see the Appendix).

\vskip 4pt
Using integration-by-parts identities~\cite{Chetyrkin:1981qh,Tkachov:1981wb,Laporta:2000dsw} and finite-field methods~\cite{vonManteuffel:2014ixa,Peraro:2016wsq}, we reduce the amplitudes to master integrals. We use \textsc{Kira}~\cite{Lange:2025fba} with \textsc{FireFly}~\cite{Klappert:2019emp} for 16 families and our own solver for the other 28, including the largest. Reducing the $x$ derivatives of the master integrals to the same basis yields a closed system of linear differential equations~\cite{Kotikov:1990kg,Remiddi:1997ny,Gehrmann:1999as}. Our solver reconstructs only the coefficients in the amplitudes and differential equations. This can reduce the number of rational functions by an order of magnitude relative to a full reduction table.

\vskip 4pt
Even at two loops, the analytic evaluation of self-energy diagrams with a vacuum-polarization insertion involves elliptic integrals~\cite{Krachkov:2023tly}. At three loops, we solve the differential equations in $x$ numerically at sixteen values of the dimensional regulator, \mbox{$\epsilon=\pm j\times10^{-3}$} with $j=1,\ldots,8$, and interpolate the renormalized sums to $\epsilon=0$. We compute the boundary values at $x=1/2$ by auxiliary mass flow~\cite{Liu:2017jxz,Liu:2021wks,Liu:2022mfb}, using \mbox{AMFlow}~\cite{Liu:2022chg,Huang:2026rjb} with our solver and up to 400 digits of working precision. Using \textsc{Arb}~\cite{Johansson:2017arb} for arbitrary-precision arithmetic, we evaluate~\eqref{eq:X50} along a contour in the \mbox{complex $x$ plane} that avoids poles in the coefficients of the differential equations. Near each endpoint, we match the solution to a generalized power series and integrate term by term.

\vskip 4pt
\noindent{\bf The complete coefficient $\bm{C_{50}}$.}~Summing the nine gauge-invariant contributions in Table~\ref{tab:results}, we obtain
\begin{align}
C_{50} &= \Cfifty\,.
\label{eq:C50}
\end{align}
The eight sets completed here, (a) and (c)-(i), yield a combined contribution of $-11.111\,984\,903\,093\,0(1)$, close to the central value of the earlier estimate $-11.7\pm10.5$ for the contributions then unknown~\cite{Karshenboim:2019siz}. Our result for (b) lies 0.1\% below the earlier value. The difference arises from the three-loop vacuum-polarization insertion in a Coulomb line. The exact three-loop spectral function confirms our value for this term (see the Appendix).

\vskip 4pt
The two largest individual contributions, the self-energy (a) and the previously known set (b), nearly cancel. Their sum, $+0.50$, is only 6\% of (b). The remaining sets (c)-(i) thus determine the negative sign of $C_{50}$.

\begin{table}[t]
\caption{Contributions to $C_{50}$, labeled as in Figure~\ref{fig:sets}. Only (b) was previously known in full (Table~\ref{tab:loops}). SE and VP denote self-energy and vacuum polarization. Italics mark subtotals. The uncertainties for (a) and (e) reflect the spread among fits. For $C_{50}$, we include the additional margin discussed in the text. Other entries are accurate to the digits shown.}
\label{tab:results}
\small
\begin{ruledtabular}
\begin{tabular}{cll}
(a) & self-energy & $-7.818\,746\,398\,917\,26(1)$\\
\hline
(b) & VP, $\leq1$ radiative photon & $\pq8.321\,688\,903\,616\,43$\\
(c) & two-loop SE, Coulomb VP & $-0.451\,587\,288\,050\,38$\\
(d) & two-loop SE, radiative VP & $-1.022\,969\,532\,567\,99$\\
 & \emph{vacuum polarization} & $\pq6.847\,132\,082\,998\,06$\\
\hline
(e) & one Coulomb photon on loop & $-0.773\,826\,113\,342\,96(1)$\\
(f) & extra photon on electron line & $\pq0.230\,174\,475\,067\,05$\\
(g) & extra photon inside loop & $-1.087\,913\,722\,448\,18$\\
(h) & VP in connecting photon & $-0.069\,658\,148\,649\,70$\\
(i) & VP in Coulomb line & $-0.117\,458\,174\,183\,54$\\
 & \emph{light by light} & $-1.818\,681\,683\,557\,33(1)$\\
\hline
 & $C_{50}$ & $\Cfifty$\\
\end{tabular}
\end{ruledtabular}
\end{table}

\begin{figure}[t]
\centering
\raisebox{-\dp\strutbox}{\includegraphics{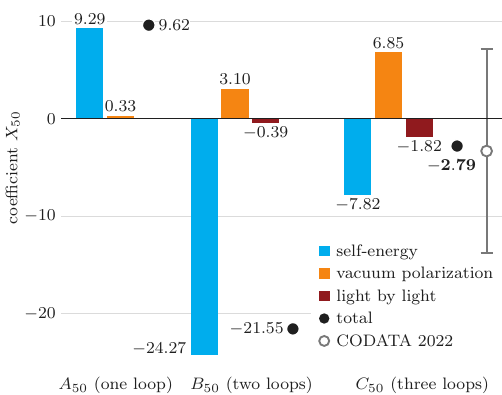}}
\caption{Binding corrections at one, two and three loops. The bars show the contributions of self-energy, vacuum polarization and light-by-light scattering to $X_{50}$ in~\eqref{eq:expansion}. Filled circles mark the sums. The open circle marks the estimate of $C_{50}$~\cite{Karshenboim:2019siz} adopted in the CODATA 2022 adjustment. Its uncertainty (error bar) is about $10^{14}$ times that of our result.}
\label{fig:hierarchy}
\end{figure}

\vskip 4pt
\noindent{\bf From self-energy to light-by-light scattering.}~The fraction of $X_{50}$ due to light-by-light scattering rises from 2\% at two loops to 65\% at three loops (Figure~\ref{fig:hierarchy}). At three loops, the self-energy (a) and vacuum polarization \mbox{(b)-(d)} are each about four times as large in magnitude as the light-by-light term but have opposite signs. Their sum is $-0.97$, compared with $-1.82$ from light-by-light scattering.

\vskip 4pt
The self-energy accounts for 97\% of $A_{50}$ and 113\% of $B_{50}$. From two to three loops, the magnitude of its contribution to $X_{50}$ decreases by a factor of three. The low-momentum behavior of the self-energy amplitude also changes. At order $x$, the leading logarithmic term is proportional to $x\ln^2 x$ at two loops and to $x\ln x$ at three loops~\cite{Karshenboim:2019siz}.

\vskip 4pt
Vacuum polarization contributes more than twice as much to $C_{50}$ as to $B_{50}$. Its largest term comes from a two-loop polarization insertion in a Coulomb line of the one-loop self-energy diagrams. This insertion contributes $2.19\,\pi\simeq6.88$ (Table~\ref{tab:loops}) and by itself offsets 88\% of the self-energy contribution to $C_{50}$.

\vskip 4pt
Two sets account for almost all of the light-by-light contribution. In (g), a radiative photon is exchanged inside the closed electron loop. In (e), three radiative photons connect the loop to the atomic electron. One Coulomb photon couples to the loop and the other to the electron. This configuration first appears at three loops. Sets (f), (h) and (i) nearly cancel, leaving $+0.04$.

\vskip 4pt
\noindent{\bf Checks and numerical uncertainty.}~The known one- and two-loop results test the full momentum integral in~\eqref{eq:X50}. At one loop, we reproduce the sum of self-energy and vacuum polarization, $A_{50}=(139/32-2\ln2)\,\pi+5\pi/48$~\cite{Eides:2000xc}, to sixteen digits. At two loops, we find $B_{50}=-21.554\,506$, in agreement with $-21.554\,47(13)$~\cite{Dowling:2009md,Mohr:2024kco}. For the light-by-light contribution alone, we obtain $-0.122\,916\,230\,\pi$, compared with $-0.122\,916\,23(3)\,\pi$~\cite{Dowling:2009md}.

\vskip 4pt
At three loops, we expand $T^{(3)}$ by regions~\cite{Beneke:1997zp} at small $x$ and isolate the constant term due to hard loop momenta. Sets (a) and (e) contribute comparable amounts to this term. Their sum agrees to ten digits with the value inferred from $C_{40}$~\cite{Melnikov:1999xp} after accounting for the other sets.

\vskip 4pt
After on-shell renormalization, the poles in $\epsilon$ must cancel within each gauge-invariant set. This tests the amplitudes, counterterms and momentum integration together. At $|\epsilon|=10^{-3}$, individual self-energy families can contribute as much as $10^7|C_{50}|$ in magnitude. For the renormalized self-energy, the fitted coefficients of $1/\epsilon^2$ and $1/\epsilon$ are both below $10^{-17}$ in magnitude.

\vskip 4pt
Repeating the fits without the two points closest to $\epsilon=0$, where the cancellations are strongest, changes the finite parts by at most $9\times10^{-15}$. The spread among fits is largest for (a) and (e). Errors that vary smoothly with $\epsilon$ could bias all fits similarly. To allow for such errors, we take the uncertainty in~\eqref{eq:C50} to be about eight times the sum of the individual error estimates. The Appendix describes the fits and independent checks.

\vskip 4pt
\begin{samepage}
\noindent{\bf Spectroscopic implications.}~With the CODATA 2022 constants, the coefficient multiplying $C_{50}$ in $\Delta E_{1{\rm S}}/h$ is 31.99~Hz for hydrogen and 1.025~kHz for $^4$He$^+$. The $C_{50}$ term in~\eqref{eq:expansion} thus gives
\begin{align}
\frac{\Delta E_{1{\rm S}}}{h} &= \left\{\begin{array}{ll}-89.27~{\rm Hz}&({\rm H})\,,\\[4pt]-2.860~{\rm kHz}\quad&({}^4{\rm He}^+)\,.\end{array}\right.
\label{eq:levels}
\end{align}
Light-by-light scattering contributes $-58$~Hz in hydrogen and $-1.86$~kHz in $^4$He$^+$.
\end{samepage}

\vskip 4pt
With other inputs fixed, substituting our result for the $C_{50}$ estimate used in the CODATA 2022 adjustment raises the predicted 1S energies by 16~Hz in hydrogen and 0.52~kHz in $^4$He$^+$. The uncertainties eliminated are about twenty times as large as these shifts. The uncertainty assigned to $C_{61}(1\mathrm{S})$ in CODATA 2022 translates into 1S energy uncertainties of 0.02~kHz in hydrogen and 1.3~kHz in $^4$He$^+$. The factors $(\Za)^5$ and $(\Za)^6$ are 32 and 64 times as large in $^4$He$^+$ as in hydrogen.

\vskip 4pt
Apart from the reduced-mass factor, the $C_{50}$ shift scales as $Z^5/n^3$. The 2S shift is one eighth of the 1S shift. The full $C_{50}$ contribution to the 1S-2S frequency is therefore $+78$~Hz in hydrogen, seven to eight times the experimental uncertainty~\cite{Parthey:2011lfa,Matveev:2013orb}, and $+2.5$~kHz in $^4$He$^+$.

\vskip 4pt
For the 1S-2S transition in $^4$He$^+$, our result removes a 9.4~kHz uncertainty, comparable to the projected experimental uncertainty~\cite{deVelasco:2026qcr}. With the Rydberg constant from hydrogen and the $\alpha$-particle charge radius from muonic helium~\cite{Krauth:2021foz}, a precision measurement could test QED. Conversely, with QED as input, it could determine the radius, whose uncertainty currently limits the accuracy of the predicted frequency.

\vskip 4pt
\noindent{\bf Conclusions and discussion.}~A single short-distance coefficient, $C_{50}$, governs the nonrecoil shift of order $\alpha^3(\Za)^5m$ for all hydrogenlike $n$S states. For a static point nucleus, our calculation completes the radiative corrections from electrons and photons to the 1S and 2S energies through order $\alpha^8m$ at fixed $Z$~\cite{Mohr:2024kco,Czarnecki:2026b60,Laporta:2019fmy}. The electron self-energy dominates the leading binding correction at one and two loops. At three loops, it largely cancels against vacuum polarization, and light-by-light scattering accounts for nearly two thirds of the net negative shift.

\vskip 4pt
The contact interaction fixed by $C_{50}$ also contributes to the bound-electron $g$~factor at order $\alpha^3(\Za)^5$. As at two loops~\cite{Czarnecki:2017kva}, a complete calculation requires the energy dependence of the forward amplitude and its response to a magnetic field. The hyperfine splitting probes the spin-dependent forward amplitude, with one photon coupled to the nuclear magnetic moment. The correction of relative order $\alpha^3(\Za)$ is only partially known~\cite{Eides:2003ft,Eides:2004yw,Eides:2006hg}. For the Lamb shift itself, the individual contributions in \mbox{Table~\ref{tab:results}} provide numerical benchmarks for future analytic calculations of $C_{50}$.

\vskip 4pt
The uncertainty in $C_{50}$ is now negligible in the determination of the Rydberg constant from hydrogen spectroscopy and in the prediction of the 1S-2S frequency in $^4$He$^+$. For a point nucleus of finite mass $M$, the radiative-recoil correction of order $\alpha(\Za)^6m^2/M$ is known only in the leading double-logarithmic approximation~\cite{Mohr:2024kco,Karshenboim:2019iuq}. Its calculation would require contributions from atomic scales and the one-loop radiative correction to three-photon exchange at hard momenta. The latter could be evaluated using differential equations in $m/M$. With the recent two-loop result~\cite{Czarnecki:2026b60} and the present determination of $C_{50}$, we expect radiative recoil to dominate the remaining QED uncertainty in the 1S energies of both systems for point nuclei, with estimated uncertainties of \mbox{0.7-1~kHz} in hydrogen and \mbox{10-14~kHz} in $^4$He$^+$.

\vskip 4pt
\noindent{\bf Acknowledgments.}~This work was supported in part by the Start-up Research Fund of Southeast University (No.\,RF1028624160). The computations took five weeks on a six-node cluster with 128 cores per node and required more than $10^5$ CPU hours, primarily to determine the boundary values of the master integrals. Large language models were used under the author's direction to assist with writing scripts, managing computations and editing the manuscript. The author takes full responsibility for the results and the final manuscript.

\AddToHook{env/thebibliography/begin}{\interlinepenalty=10000\relax}
\makeatletter
\let\auto@bib\@empty
\let\write@bibliographystyle\relax
\makeatother

\providecommand{\href}[2]{#2}\begingroup\raggedright\endgroup

\appendix
\PRLappendixtitle

\noindent\emph{Renormalization.}~We calculate $C_{50}$ in Feynman gauge and renormalize on shell. The external electron legs supply the wave-function renormalization constant $Z_2$. We insert the mass counterterm $\delta m$ on internal electron lines and subtract the vacuum-polarization function at zero momentum transfer. By the Ward identity, the Coulomb vertices need no separate counterterm. The momentum integral for $C_{50}$ requires $\delta m$ and $Z_2$ through two loops. We compute them from on-shell integrals and reproduce the known results~\cite{Melnikov:2000zc}. Counterterms proportional to the Born amplitude give scaleless integrals unless accompanied by vacuum polarization. In (e), (h) and (i), the poles cancel without mass or wave-function counterterms once any vacuum-polarization insertions have been renormalized.

\vskip 4pt
\noindent\emph{Extracting the finite part.}~In $d=4-2\epsilon$ dimensions, the radial measure in~\eqref{eq:X50} acquires a factor $(K/m)^{-2\epsilon}$. For a dimensionally regulated set, we expand the renormalized sum as $\sum_k a_k\epsilon^k$. Its finite part $a_0$ gives the contribution to $C_{50}$. Common factors of $1+O(\epsilon)$ leave $a_0$ unchanged once the poles cancel. The nearest other possible singularities from the endpoint integrals are at $\epsilon=\pm1/14$, well outside our sampling interval. To test pole cancellation, we first fit a Laurent series from $\epsilon^{-6}$ through $\epsilon^9$ with all coefficients free. In (a), individual families contribute up to $10^2$ to $a_{-2}$ and $a_{-1}$. The fit to the renormalized sum gives $a_{-2}=4\times10^{-18}$ and \mbox{$a_{-1}=-8\times10^{-18}$}.

\vskip 4pt
We then impose pole cancellation and interpolate the sixteen values with a polynomial of degree 15~\cite{Liu:2022chg}. We estimate the truncation error of the 16-point interpolation at $\epsilon=0$ to be below $10^{-19}$. We repeat the fits after omitting points at the smallest or largest $|\epsilon|$. For (a), we average the results of the constrained fits, which agree to $9\times10^{-15}$. For (e), we average the results of the constrained and unconstrained fits, which agree to $3\times10^{-15}$. We estimate the numerical uncertainty of the other sets at $10^{-16}$. The six families of (e) form three mirror pairs under reversal of the electron line. The independently computed integrals for each mirror pair agree to $3\times10^{-22}$ for $|\epsilon|\leq2\times10^{-3}$ and to $5\times10^{-15}$ at the other sample points.

\vskip 4pt
\noindent\emph{Independent checks of the calculation.}~A second diagram generator gives the same number of diagrams for each set. For diagrams without closed loops, we also find a one-to-one match. At $x=1/2$, we test the cancellation of terms linear in $1-\xi$, where $\xi=1$ denotes Feynman gauge. In each of (a) and (e)-(g), the residual is at most $10^{-30}$ of the largest individual family contribution. To test the Ward identity for (a), we replace one Coulomb vertex $\gamma^0$ by $\gamma\cdot k$. At fixed momentum, this test requires the three-loop contributions to $\delta m$ and $Z_2$ without closed electron loops. At $x=1/2$, the residual is at most $5.5\times10^{-28}$ of the largest family contribution.

\vskip 4pt
We reduce all 44 families independently with both \textsc{Kira} and our solver. The two reductions agree for every coefficient of the amplitudes and differential equations at the points tested. For 41 families, we also compare the hard $x^0$ term of each master integral with an independently evaluated on-shell integral at $K=0$ for all sixteen values of $\epsilon$. This tests both the boundary values and the solution of the differential equations. The comparison identifies two boundary values with lower precision. We retain them because correcting both would shift $C_{50}$ by less than $10^{-14}$, within our quoted uncertainty. For the remaining three families, all in (e), the comparison of mirror pairs tests the boundary values indirectly.

\vskip 4pt
An independent program evaluates the momentum integral for all 44 families at $\epsilon=\pm10^{-3}$ and $\pm8\times10^{-3}$. Using these evaluations in the fit changes $C_{50}$ by $1.5\times10^{-17}$. A second implementation of the one-loop vacuum-polarization function reproduces (c) and (i) to within $3\times10^{-19}$. Another independent program that combines the contributions and fits the sums reproduces $C_{50}$ to within $10^{-14}$.

\begin{table}[t]
\caption{Contributions of the eight subsets of (b) to $C_{50}/\pi$, in the normalization of the earlier calculations~\cite{Eides:2003ft,Eides:2006hg}. Multiplying the sum by $\pi$ gives the entry for (b) in Table~\ref{tab:results}. Here $\Pi_l$ denotes an $l$-loop vacuum-polarization insertion. C and R indicate insertions in Coulomb and radiative photons, respectively.}
\label{tab:loops}
\small
\begin{ruledtabular}
\begin{tabular}{lll}
 & this work & earlier\\
\hline
\multicolumn{3}{l}{\emph{no radiative photon}}\\
$\Pi_1^3$ (C) & $-0.021\,458\,354\,622$ & $-0.021\,458(1)$\\
$\Pi_1\Pi_2$ (C) & $-0.390\,151\,740\,487$ & $-0.390\,152(7)$\\
$\Pi_3$ (C) & $\pq1.012\,985\,056\,350$ & $\pq1.015\,88(5)$\\
\hline
\multicolumn{3}{l}{\emph{one radiative photon}}\\
$\Pi_1^2$ (C) & $\pq0.077\,245\,964\,134$ & $\pq0.0773(4)$\\
$\Pi_2$ (C) & $\pq2.191\,245\,641\,513$ & $\pq2.1913(4)$\\
$\Pi_1$ (C), $\Pi_1$ (R) & $\pq0.037\,331\,399\,526$ & $\pq0.037\,36(1)$\\
$\Pi_1^2$ (R) & $-0.012\,608\,357\,732$ & $-0.012\,610(3)$\\
$\Pi_2$ (R) & $-0.245\,713\,760\,916$ & $-0.245\,71(7)$\\
\hline
sum & $\pq2.648\,875\,847\,767$ & $\pq2.6519(6)$\\
\end{tabular}
\end{ruledtabular}
\vspace{-4pt}
\end{table}

\vskip 4pt
\noindent\emph{Low-momentum expansion.}~At fixed nonzero $\epsilon$, the powers of $x$ in the small-$x$ expansion distinguish the contributions from different momentum regions~\cite{Beneke:1997zp}. The region in which all loop momenta are of order $m$ gives integer powers of $x$. A loop momentum of order $K$ or $K^2/m$ introduces a factor $x^{-\epsilon}$ or $x^{-2\epsilon}$, respectively. We isolate the hard part before expanding in $\epsilon$. Expanding these factors generates logarithms of $x$.

\vskip 4pt
The pure self-energy part of $B_{40}$ fixes the coefficient of $x\ln x$ in the amplitude for (a)~\cite{Karshenboim:2019siz}. We reproduce this coefficient to eighteen digits. The earlier analysis~\cite{Karshenboim:2019siz} anticipated both the absence of an $x\ln^2 x$ term in (a) and a possible cancellation between self-energy and vacuum polarization in $C_{50}$. Set (e) supplies a small additional $x\ln x$ term absent from the estimate.

\vskip 4pt
\noindent\emph{Vacuum-polarization subsets.}~For six of the eight subsets in Table~\ref{tab:loops}, our results agree with the earlier values within the published uncertainties. For a seventh, the difference is less than three times the quoted uncertainty. We use separate integral families for the subsets with $\Pi_3$ or an insertion in a radiative photon. For the other four, we integrate products of one- and two-loop functions directly in four dimensions.

\vskip 4pt
For the $\Pi_3$ insertion, our result lies 0.3\% below the earlier value, well outside its quoted uncertainty. The spectral function $\rho(t)$ of the three-loop vacuum polarization is now known exactly~\cite{C50:Onishchenko2024} and provides an independent check. For a vacuum-polarization insertion in the Born amplitude, the contribution to~\eqref{eq:X50} is proportional to the moment $\int_1^\infty dt\,t^{-5/2}\rho(t)$, where $t$ is the squared invariant mass in units of $4m^2$. This representation reproduces the known contributions from a single one- or two-loop vacuum-polarization insertion. For the $\Pi_3$ contribution to $C_{50}/\pi$, the spectral integral gives $1.012\,985\,056\,350\,270\,374$, in agreement with our direct calculation to all 19 digits. The earlier calculation used an interpolation of the three-loop polarization function. For the corresponding hyperfine coefficient in the normalization of Ref.~\cite{Eides:2003ft}, the interpolation gives $1.6479(5)$, compared with $1.654\,735$ from the exact spectral function. This comparison suggests that the interpolation accounts for the 0.3\% discrepancy in the $\Pi_3$ contribution to the Lamb shift.

\vskip 4pt
\noindent\emph{One-particle-reducible subsets.}~Earlier work covered one-particle-reducible subsets of (a), (c) and (d)~\cite{Eides:2004yw,Eides:2006hg}. The subsets of (c) and (d) are separately gauge invariant. In the normalization of Table~\ref{tab:loops}, we find $-0.139\,987$ for the subset of (d), compared with $-0.139\,97(1)$. For the subset of (c), we obtain $-0.062\,496$. Eides and Shelyuto quote $-0.006\,25(1)$~\cite{Eides:2006hg}. Evaluating their integral directly with the one-loop functions of~\cite{Eides:2004yw}, we again obtain $-0.062\,496$. The subset of (a) is gauge dependent. In the Fried-Yennie gauge, with the renormalization convention of~\cite{Eides:2004yw}, we reproduce the published value of $-5.321\,93(1)$.


\begin{thebibliography}{10}\itemsep=1.1mm\small

\bibitem{Lamb:1947zz}
W.~E. Lamb and R.~C. Retherford, \emph{{Fine Structure of the Hydrogen Atom by
  a Microwave Method}},
  \href{https://doi.org/10.1103/PhysRev.72.241}{\emph{Phys. Rev.} {\bfseries
  72} (1947) 241}.

\bibitem{Bethe:1947id}
H.~A. Bethe, \emph{{The Electromagnetic shift of energy levels}},
  \href{https://doi.org/10.1103/PhysRev.72.339}{\emph{Phys. Rev.} {\bfseries
  72} (1947) 339}.

\bibitem{Maisenbacher:2026nau}
L.~Maisenbacher, V.~Wirthl, A.~Matveev, A.~Grinin, R.~Pohl, T.~W. H{\"a}nsch
  et~al., \emph{{Sub-part-per-trillion test of the Standard Model with atomic
  hydrogen}}, \href{https://doi.org/10.1038/s41586-026-10124-3}{\emph{Nature}
  {\bfseries 650} (2026) 845}
  [\href{https://arxiv.org/abs/2602.14980}{{\ttfamily 2602.14980}}].

\bibitem{Bezginov:2019mdi}
N.~Bezginov, T.~Valdez, M.~Horbatsch, A.~Marsman, A.~C. Vutha and E.~A.
  Hessels, \emph{{A measurement of the atomic hydrogen Lamb shift and the
  proton charge radius}},
  \href{https://doi.org/10.1126/science.aau7807}{\emph{Science} {\bfseries 365}
  (2019) 1007}.

\bibitem{Grinin:2020txk}
A.~Grinin, A.~Matveev, D.~C. Yost, L.~Maisenbacher, V.~Wirthl, R.~Pohl et~al.,
  \emph{{Two-photon frequency comb spectroscopy of atomic hydrogen}},
  \href{https://doi.org/10.1126/science.abc7776}{\emph{Science} {\bfseries 370}
  (2020) abc7776}.

\bibitem{Bullis:2026ebw}
R.~G. Bullis, W.~L. Tavis, M.~R. Weiss, J.~O. Cisneros, A.~J. Cheeseman, U.~D.
  Jentschura et~al., \emph{{Precision Spectroscopy of 2S-$n$S Transitions in
  Atomic Hydrogen: A Determination of the Proton Charge Radius}},
  \href{https://doi.org/10.1103/lgl2-6cb8}{\emph{Phys. Rev. Lett.} {\bfseries
  136} (2026) 123001} [\href{https://arxiv.org/abs/2604.26401}{{\ttfamily
  2604.26401}}].

\bibitem{Parthey:2011lfa}
C.~G. Parthey et~al., \emph{{Improved Measurement of the Hydrogen 1{S}-2{S}
  Transition Frequency}},
  \href{https://doi.org/10.1103/PhysRevLett.107.203001}{\emph{Phys. Rev. Lett.}
  {\bfseries 107} (2011) 203001}
  [\href{https://arxiv.org/abs/1107.3101}{{\ttfamily 1107.3101}}].

\bibitem{Matveev:2013orb}
A.~Matveev et~al., \emph{{Precision Measurement of the Hydrogen 1S-2S Frequency
  via a 920-km Fiber Link}},
  \href{https://doi.org/10.1103/PhysRevLett.110.230801}{\emph{Phys. Rev. Lett.}
  {\bfseries 110} (2013) 230801}.

\bibitem{Mohr:2024kco}
P.~J. Mohr, D.~B. Newell, B.~N. Taylor and E.~Tiesinga, \emph{{CODATA
  recommended values of the fundamental physical constants: 2022}},
  \href{https://doi.org/10.1103/RevModPhys.97.025002}{\emph{Rev. Mod. Phys.}
  {\bfseries 97} (2025) 025002}
  [\href{https://arxiv.org/abs/2409.03787}{{\ttfamily 2409.03787}}].

\bibitem{Pohl:2010zza}
R.~Pohl et~al., \emph{{The size of the proton}},
  \href{https://doi.org/10.1038/nature09250}{\emph{Nature} {\bfseries 466}
  (2010) 213}.

\bibitem{Antognini:2013txn}
A.~Antognini et~al., \emph{{Proton Structure from the Measurement of 2{S}-2{P}
  Transition Frequencies of Muonic Hydrogen}},
  \href{https://doi.org/10.1126/science.1230016}{\emph{Science} {\bfseries 339}
  (2013) 417}.

\bibitem{Grundeman:2023juv}
E.~L. Gr{\"u}ndeman, V.~Barb{\'e}, A.~{Mart{\'\i}nez de Velasco}, C.~Roth,
  M.~Collombon, J.~J. Krauth et~al., \emph{{Laser excitation of the 1S-2S
  transition in singly-ionized helium}},
  \href{https://doi.org/10.1038/s42005-024-01891-4}{\emph{Commun. Phys.}
  {\bfseries 7} (2024) 414} [\href{https://arxiv.org/abs/2308.13271}{{\ttfamily
  2308.13271}}].

\bibitem{deVelasco:2026qcr}
A.~{Mart{\'\i}nez de Velasco} et~al., \emph{{Extreme-ultraviolet spectroscopy
  using quantum logic: a feasibility study for the 1S-2S transition in
  singly-ionized helium}},  \href{https://arxiv.org/abs/2608.23516}{{\ttfamily
  2608.23516}}.

\bibitem{Eides:2000xc}
M.~I. Eides, H.~Grotch and V.~A. Shelyuto, \emph{{Theory of light hydrogenlike
  atoms}}, \href{https://doi.org/10.1016/S0370-1573(00)00077-6}{\emph{Phys.
  Rept.} {\bfseries 342} (2001) 63}
  [\href{https://arxiv.org/abs/hep-ph/0002158}{{\ttfamily hep-ph/0002158}}].

\bibitem{Karplus:1951zz}
R.~Karplus, A.~Klein and J.~Schwinger, \emph{{Electrodynamic Displacement of
  Atomic Energy Levels}},
  \href{https://doi.org/10.1103/PhysRev.84.597}{\emph{Phys. Rev.} {\bfseries
  84} (1951) 597}.

\bibitem{Baranger:1951zz}
M.~Baranger, \emph{{Relativistic Corrections to the Lamb Shift}},
  \href{https://doi.org/10.1103/PhysRev.84.866}{\emph{Phys. Rev.} {\bfseries
  84} (1951) 866}.

\bibitem{Karplus:1952zza}
R.~Karplus, A.~Klein and J.~Schwinger, \emph{{Electrodynamic Displacement of
  Atomic Energy Levels. {II}. {Lamb} Shift}},
  \href{https://doi.org/10.1103/PhysRev.86.288}{\emph{Phys. Rev.} {\bfseries
  86} (1952) 288}.

\bibitem{Baranger:1953zz}
M.~Baranger, H.~A. Bethe and R.~P. Feynman, \emph{{Relativistic Correction to
  the Lamb Shift}}, \href{https://doi.org/10.1103/PhysRev.92.482}{\emph{Phys.
  Rev.} {\bfseries 92} (1953) 482}.

\bibitem{Pachucki:1994ega}
K.~Pachucki, \emph{{Complete two-loop binding correction to the Lamb shift}},
  \href{https://doi.org/10.1103/PhysRevLett.72.3154}{\emph{Phys. Rev. Lett.}
  {\bfseries 72} (1994) 3154}.

\bibitem{Eides:1995ey}
M.~I. Eides and V.~A. Shelyuto, \emph{{Corrections of order
  $\alpha^2(Z\alpha)^5$ to hyperfine splitting and Lamb shift}},
  \href{https://doi.org/10.1103/PhysRevA.52.954}{\emph{Phys. Rev. A} {\bfseries
  52} (1995) 954} [\href{https://arxiv.org/abs/hep-ph/9501303}{{\ttfamily
  hep-ph/9501303}}].

\bibitem{Weitz:1994zz}
M.~Weitz, A.~Huber, F.~Schmidt-Kaler, D.~Leibfried and T.~W. H{\"a}nsch,
  \emph{{Precision measurement of the hydrogen and deuterium 1{S} ground state
  {Lamb} shift}}, \href{https://doi.org/10.1103/PhysRevLett.72.328}{\emph{Phys.
  Rev. Lett.} {\bfseries 72} (1994) 328}.

\bibitem{Melnikov:1999xp}
K.~Melnikov and T.~van Ritbergen, \emph{{Three-loop slope of the {Dirac} form
  factor and the 1{S} {Lamb} shift in hydrogen}},
  \href{https://doi.org/10.1103/PhysRevLett.84.1673}{\emph{Phys. Rev. Lett.}
  {\bfseries 84} (2000) 1673}
  [\href{https://arxiv.org/abs/hep-ph/9911277}{{\ttfamily hep-ph/9911277}}].

\bibitem{Eides:2003ft}
M.~I. Eides and V.~A. Shelyuto, \emph{{New polarization operator contributions
  to Lamb shift and hyperfine splitting}},
  \href{https://doi.org/10.1103/PhysRevA.68.042106}{\emph{Phys. Rev. A}
  {\bfseries 68} (2003) 042106}
  [\href{https://arxiv.org/abs/hep-ph/0305184}{{\ttfamily hep-ph/0305184}}].

\bibitem{Eides:2006hg}
M.~I. Eides and V.~A. Shelyuto, \emph{{Three-loop radiative corrections to Lamb
  shift and hyperfine splitting}},
  \href{https://doi.org/10.1139/P07-012}{\emph{Can. J. Phys.} {\bfseries 85}
  (2007) 509} [\href{https://arxiv.org/abs/physics/0612244}{{\ttfamily
  physics/0612244}}].

\bibitem{Eides:2004yw}
M.~I. Eides and V.~A. Shelyuto, \emph{{Three-loop reducible radiative photon
  contributions to Lamb shift and hyperfine splitting}},
  \href{https://doi.org/10.1103/PhysRevA.70.022506}{\emph{Phys. Rev. A}
  {\bfseries 70} (2004) 022506}
  [\href{https://arxiv.org/abs/physics/0405039}{{\ttfamily physics/0405039}}].

\bibitem{Karshenboim:2019siz}
S.~G. Karshenboim and V.~A. Shelyuto, \emph{{Three-loop radiative corrections
  to the 1$s$ Lamb shift in hydrogen}},
  \href{https://doi.org/10.1103/PhysRevA.100.032513}{\emph{Phys. Rev. A}
  {\bfseries 100} (2019) 032513}.

\bibitem{Karshenboim:2019iuq}
S.~G. Karshenboim, A.~Ozawa, V.~A. Shelyuto, R.~Szafron and V.~G. Ivanov,
  \emph{{The Lamb shift of the 1$s$ state in hydrogen: Two-loop and three-loop
  contributions}},
  \href{https://doi.org/10.1016/j.physletb.2019.06.023}{\emph{Phys. Lett. B}
  {\bfseries 795} (2019) 432}
  [\href{https://arxiv.org/abs/1906.11105}{{\ttfamily 1906.11105}}].

\bibitem{Yerokhin:2024cyw}
V.~A. Yerokhin, Z.~Harman and C.~H. Keitel, \emph{{Two-Loop Electron
  Self-Energy for Low Nuclear Charges}},
  \href{https://doi.org/10.1103/PhysRevLett.133.251803}{\emph{Phys. Rev. Lett.}
  {\bfseries 133} (2024) 251803}
  [\href{https://arxiv.org/abs/2411.12459}{{\ttfamily 2411.12459}}].

\bibitem{Czarnecki:2026b60}
A.~Czarnecki and M.~Puchalski, \emph{{Complete Two-Loop Binding Correction
  $B_{60}$ to the Lamb Shift in Hydrogen}},
  \href{https://arxiv.org/abs/2612.22084}{{\ttfamily 2612.22084}}.

\bibitem{Dowling:2009md}
M.~Dowling, J.~Mond{\'e}jar, J.~H. Piclum and A.~Czarnecki,
  \emph{{Radiative-nonrecoil corrections of order $\alpha^2 (Z \alpha)^5$ to
  the Lamb shift}},
  \href{https://doi.org/10.1103/PhysRevA.81.022509}{\emph{Phys. Rev. A}
  {\bfseries 81} (2010) 022509}
  [\href{https://arxiv.org/abs/0911.4078}{{\ttfamily 0911.4078}}].

\bibitem{C50:FORM5}
J.~Davies, T.~Kaneko, C.~Marinissen, T.~Ueda and J.~A.~M. Vermaseren,
  \emph{{FORM Version 5.0}},
  \href{https://arxiv.org/abs/2601.19982}{{\ttfamily 2601.19982}}.

\bibitem{Chetyrkin:1981qh}
K.~G. Chetyrkin and F.~V. Tkachov, \emph{{Integration by parts: The algorithm
  to calculate $\beta$-functions in 4 loops}},
  \href{https://doi.org/10.1016/0550-3213(81)90199-1}{\emph{Nucl. Phys. B}
  {\bfseries 192} (1981) 159}.

\bibitem{Tkachov:1981wb}
F.~V. Tkachov, \emph{{A theorem on analytical calculability of 4-loop
  renormalization group functions}},
  \href{https://doi.org/10.1016/0370-2693(81)90288-4}{\emph{Phys. Lett. B}
  {\bfseries 100} (1981) 65}.

\bibitem{Laporta:2000dsw}
S.~Laporta, \emph{{High-precision calculation of multiloop Feynman integrals by
  difference equations}},
  \href{https://doi.org/10.1142/S0217751X00002159}{\emph{Int. J. Mod. Phys. A}
  {\bfseries 15} (2000) 5087}
  [\href{https://arxiv.org/abs/hep-ph/0102033}{{\ttfamily hep-ph/0102033}}].

\bibitem{vonManteuffel:2014ixa}
A.~von Manteuffel and R.~M. Schabinger, \emph{{A novel approach to integration
  by parts reduction}},
  \href{https://doi.org/10.1016/j.physletb.2015.03.029}{\emph{Phys. Lett. B}
  {\bfseries 744} (2015) 101}
  [\href{https://arxiv.org/abs/1406.4513}{{\ttfamily 1406.4513}}].

\bibitem{Peraro:2016wsq}
T.~Peraro, \emph{{Scattering amplitudes over finite fields and multivariate
  functional reconstruction}},
  \href{https://doi.org/10.1007/JHEP12(2016)030}{\emph{JHEP} {\bfseries 12}
  (2016) 030} [\href{https://arxiv.org/abs/1608.01902}{{\ttfamily
  1608.01902}}].

\bibitem{Lange:2025fba}
F.~Lange, J.~Usovitsch and Z.~Wu, \emph{{Kira 3: integral reduction with
  efficient seeding and optimized equation selection}},
  \href{https://doi.org/10.1016/j.cpc.2025.109999}{\emph{Comput. Phys. Commun.}
  {\bfseries 322} (2026) 109999}
  [\href{https://arxiv.org/abs/2505.20197}{{\ttfamily 2505.20197}}].

\bibitem{Klappert:2019emp}
J.~Klappert and F.~Lange, \emph{{Reconstructing rational functions with
  FireFly}}, \href{https://doi.org/10.1016/j.cpc.2019.106951}{\emph{Comput.
  Phys. Commun.} {\bfseries 247} (2020) 106951}
  [\href{https://arxiv.org/abs/1904.00009}{{\ttfamily 1904.00009}}].

\bibitem{Kotikov:1990kg}
A.~V. Kotikov, \emph{{Differential equations method: New technique for massive
  Feynman diagrams calculation}},
  \href{https://doi.org/10.1016/0370-2693(91)90413-K}{\emph{Phys. Lett. B}
  {\bfseries 254} (1991) 158}.

\bibitem{Remiddi:1997ny}
E.~Remiddi, \emph{{Differential equations for Feynman graph amplitudes}},
  \href{https://doi.org/10.1007/BF03185566}{\emph{Nuovo Cim. A} {\bfseries 110}
  (1997) 1435} [\href{https://arxiv.org/abs/hep-th/9711188}{{\ttfamily
  hep-th/9711188}}].

\bibitem{Gehrmann:1999as}
T.~Gehrmann and E.~Remiddi, \emph{{Differential equations for two-loop
  four-point functions}},
  \href{https://doi.org/10.1016/S0550-3213(00)00223-6}{\emph{Nucl. Phys. B}
  {\bfseries 580} (2000) 485}
  [\href{https://arxiv.org/abs/hep-ph/9912329}{{\ttfamily hep-ph/9912329}}].

\bibitem{Krachkov:2023tly}
P.~A. Krachkov and R.~N. Lee, \emph{{Two-loop corrections to Lamb shift and
  hyperfine splitting in hydrogen via multi-loop methods}},
  \href{https://doi.org/10.1007/JHEP07(2023)211}{\emph{JHEP} {\bfseries 07}
  (2023) 211} [\href{https://arxiv.org/abs/2306.13369}{{\ttfamily
  2306.13369}}].

\bibitem{Liu:2017jxz}
X.~Liu, Y.-Q. Ma and C.-Y. Wang, \emph{{A Systematic and Efficient Method to
  Compute Multi-loop Master Integrals}},
  \href{https://doi.org/10.1016/j.physletb.2018.02.026}{\emph{Phys. Lett. B}
  {\bfseries 779} (2018) 353}
  [\href{https://arxiv.org/abs/1711.09572}{{\ttfamily 1711.09572}}].

\bibitem{Liu:2021wks}
X.~Liu and Y.-Q. Ma, \emph{{Multiloop corrections for collider processes using
  auxiliary mass flow}},
  \href{https://doi.org/10.1103/PhysRevD.105.L051503}{\emph{Phys. Rev. D}
  {\bfseries 105} (2022) L051503}
  [\href{https://arxiv.org/abs/2107.01864}{{\ttfamily 2107.01864}}].

\bibitem{Liu:2022mfb}
Z.-F. Liu and Y.-Q. Ma, \emph{{Determining Feynman Integrals with Only Input
  from Linear Algebra}},
  \href{https://doi.org/10.1103/PhysRevLett.129.222001}{\emph{Phys. Rev. Lett.}
  {\bfseries 129} (2022) 222001}
  [\href{https://arxiv.org/abs/2201.11637}{{\ttfamily 2201.11637}}].

\bibitem{Liu:2022chg}
X.~Liu and Y.-Q. Ma, \emph{{AMFlow: A Mathematica package for Feynman integrals
  computation via auxiliary mass flow}},
  \href{https://doi.org/10.1016/j.cpc.2022.108565}{\emph{Comput. Phys. Commun.}
  {\bfseries 283} (2023) 108565}
  [\href{https://arxiv.org/abs/2201.11669}{{\ttfamily 2201.11669}}].

\bibitem{Huang:2026rjb}
R.-J. Huang, X.~Liu and Y.-Q. Ma, \emph{{AMFlow 2.0: significant algorithmic
  and software improvements for Feynman integral evaluation}},
  \href{https://arxiv.org/abs/2607.08477}{{\ttfamily 2607.08477}}.

\bibitem{Johansson:2017arb}
F.~Johansson, \emph{{Arb: efficient arbitrary-precision midpoint-radius
  interval arithmetic}},
  \href{https://doi.org/10.1109/TC.2017.2690633}{\emph{IEEE Trans. Comput.}
  {\bfseries 66} (2017) 1281}
  [\href{https://arxiv.org/abs/1611.02831}{{\ttfamily 1611.02831}}].

\bibitem{Beneke:1997zp}
M.~Beneke and V.~A. Smirnov, \emph{{Asymptotic expansion of Feynman integrals
  near threshold}},
  \href{https://doi.org/10.1016/S0550-3213(98)00138-2}{\emph{Nucl. Phys. B}
  {\bfseries 522} (1998) 321}
  [\href{https://arxiv.org/abs/hep-ph/9711391}{{\ttfamily hep-ph/9711391}}].

\bibitem{Krauth:2021foz}
J.~J. Krauth et~al., \emph{{Measuring the {\ensuremath{\alpha}}-particle charge
  radius with muonic helium-4 ions}},
  \href{https://doi.org/10.1038/s41586-021-03183-1}{\emph{Nature} {\bfseries
  589} (2021) 527}.

\bibitem{Laporta:2019fmy}
S.~Laporta, \emph{{High-precision calculation of the 4-loop QED contribution to
  the slope of the Dirac form factor}},
  \href{https://doi.org/10.1016/j.physletb.2019.135137}{\emph{Phys. Lett. B}
  {\bfseries 800} (2020) 135137}
  [\href{https://arxiv.org/abs/1910.01248}{{\ttfamily 1910.01248}}].

\bibitem{Czarnecki:2017kva}
A.~Czarnecki, M.~Dowling, J.~Piclum and R.~Szafron, \emph{{Two-loop binding
  corrections to the electron gyromagnetic factor}},
  \href{https://doi.org/10.1103/PhysRevLett.120.043203}{\emph{Phys. Rev. Lett.}
  {\bfseries 120} (2018) 043203}
  [\href{https://arxiv.org/abs/1711.00190}{{\ttfamily 1711.00190}}].

\bibitem{Melnikov:2000zc}
K.~Melnikov and T.~van Ritbergen, \emph{{The three-loop on-shell
  renormalization of QCD and QED}},
  \href{https://doi.org/10.1016/S0550-3213(00)00526-5}{\emph{Nucl. Phys. B}
  {\bfseries 591} (2000) 515}
  [\href{https://arxiv.org/abs/hep-ph/0005131}{{\ttfamily hep-ph/0005131}}].

\bibitem{C50:Onishchenko2024}
A.~I. Onishchenko, \emph{{Three-loop moments and spectral density of photon
  polarization function in QED}},
  \href{https://doi.org/10.54546/NaturalSciRev.100102}{\emph{Natural Sci. Rev.}
  {\bfseries 1} (2024) 2} [\href{https://arxiv.org/abs/2212.03502}{{\ttfamily
  2212.03502}}].

\end{thebibliography}
\end{document}